\documentclass[11pt]{article}
\usepackage[preprint]{acl}
\usepackage{times}
\usepackage{latexsym}
\usepackage[T1]{fontenc}
\usepackage[utf8]{inputenc}
\usepackage{microtype}
\usepackage{inconsolata}
\usepackage{graphicx}
\usepackage{amssymb}

\newif\ifarr
\newif\ifarrreview
\newif\ifqualitativeappendices
\usepackage{booktabs}
\usepackage{array}
\usepackage{amsmath}
\usepackage{placeins}
\usepackage{pgfplots}
\pgfplotsset{compat=1.18}
\pgfplotsset{frontier legend/.style={legend style={font=\tiny, at={(0.98,0.03)}, anchor=south east,
  draw=none, fill=none, row sep=-2pt}}}
\usepackage{xspace}

\newcommand{\CollESCIDS}{8.8}

\newcommand{\CollESCIS}{9.4}

\newcommand{\DsMacroDHigh}{\ensuremath{-}14.9}
\newcommand{\DsMacroDLow}{\ensuremath{-}12.1}

\newcommand{\DsMacroDSHigh}{\ensuremath{+}10.3}
\newcommand{\DsMacroDSLow}{\ensuremath{+}20.3}
\newcommand{\DsMacroDSRound}{20}
\newcommand{\DsMacroS}{\ensuremath{+}15.7}
\newcommand{\DsMacroSRound}{16}

\newcommand{\LostAL}{39}
\newcommand{\LostESCI}{33}

\newcommand{\LostMax}{39}

\newcommand{\ReconESCIDS}{0.867}

\newcommand{\ReconESCIS}{0.872}

\newcommand{\UnseenRedDMax}{80}
\newcommand{\UnseenRedDMin}{36}

\newcommand{\AllCollideAL}{34}

\newcommand{\ScatALD}{55.7}

\newcommand{\ScatALOr}{18.1}
\newcommand{\ScatALS}{11.4}
\newcommand{\ScatESCID}{17.6}
\newcommand{\ScatESCIDS}{4.5}

\newcommand{\ScatESCIDfive}{24.2}
\newcommand{\ScatESCIOr}{5.9}
\newcommand{\ScatESCIS}{3.6}

\newcommand{\ScatMLOr}{77.9}

\newcommand{\ScatMSOr}{16.9}
\newcommand{\ScatMSS}{12.5}

\newcommand{\ScatOrMax}{18.1}
\newcommand{\ScatOrMin}{5.9}

\newcommand{\SepESCID}{75}
\newcommand{\SepESCIDS}{64}

\newcommand{\SepESCIDfive}{71}
\newcommand{\SepESCIOr}{52}
\newcommand{\SepESCIS}{52}

\newcommand{\SepMLOr}{84}

\newcommand{\SepOrMax}{85}
\newcommand{\SepOrMin}{52}

\newcommand{\DPvalAL}{$p<0.001$}
\newcommand{\DPvalESCI}{$p=0.001$}

\newcommand{\RedDvsOMax}{96}
\newcommand{\RedDvsOMin}{18}

\newcommand{\ResolutionALD}{96}
\newcommand{\ResolutionALO}{61}
\newcommand{\ResolutionESCID}{89}
\newcommand{\ResolutionESCIO}{67}
\newcommand{\SPvalAL}{$p<0.001$}

\newcommand{\SPvalMS}{$p=0.02$}
\newcommand{\SidALD}{0.0104}
\newcommand{\SidALO}{0.0308}
\newcommand{\SidESCID}{0.0175}
\newcommand{\SidESCIO}{0.0288}

\newcommand{\UnseenRedDSvsOMax}{29}
\newcommand{\UnseenRedDSvsOMin}{5}

\newcommand{\MLHoCollapsedO}{four}

\newcommand{\MLHoTried}{six}

\newcommand{\DscsRhoHigh}{0.2}
\newcommand{\DscsRhoLow}{0.05}
\newcommand{\GPUsPerRun}{8}
\newcommand{\GeneratorGPUModel}{H100}
\newcommand{\LargestCatalogSize}{25.0M}
\newcommand{\MainConfigurations}{six}
\newcommand{\MainRqvaeRuns}{90}
\newcommand{\PublicCatalogs}{five}
\newcommand{\RetrievalTasks}{four}
\newcommand{\RqvaeGPUModel}{A100}
\newcommand{\SmallestCatalogSize}{10K}
\newcommand{\TokenizerSeeds}{three}
\newcommand{\RqvaeRefitEpochs}{50}
\newcommand{\NqLatentDim}{32}
\newcommand{\NqEpochs}{750}
\newcommand{\NqBatchSize}{1,024}
\newcommand{\NqLearningRate}{$10^{-3}$}
\newcommand{\NqWarmupEpochs}{50}
\newcommand{\NqKmeansSampleSize}{100K}
\newcommand{\NqDFiveWeight}{$2.4\times10^{-5}$}
\newcommand{\NqDTwentyWeight}{$9.5\times10^{-5}$}
\newcommand{\NqDSFiveWeight}{$1.9\times10^{-5}$}
\newcommand{\NqDSTwentyWeight}{$7.6\times10^{-5}$}
\newcommand{\NqCptExamples}{--}
\newcommand{\NqSftExamples}{200K}
\newcommand{\NqTestSet}{7,830 queries}

\newcommand{\NqCptSetting}{--}
\newcommand{\NqDocuments}{109,739}

\newcommand{\dscs}{DSCS\xspace}
\newcommand{\saqr}{SAQR\xspace}
\newcommand{\orig}{Orig.\xspace}
\newcommand{\sg}{\operatorname{sg}}

\arrtrue
\providecommand{\Description}[1]{}
\usepackage{adjustbox}
\newenvironment{fitbox}{\begin{adjustbox}{max width=\linewidth}}{\end{adjustbox}}
\makeatletter\g@addto@macro\@floatboxreset{\centering}\makeatother
\usepackage{stfloats}

\pgfplotsset{frontier legend/.style={legend columns=3, legend style={font=\tiny, at={(1.08,-0.42)},
  anchor=north, draw=none, fill=none, /tikz/every even column/.append style={column sep=0.8em}}}}

\title{Distinct Semantic IDs for Generative Retrieval via Collision Separation with Stage-Aware Quantized Residuals}

\ifarr
\author{
  \textbf{Anjie Fang\textsuperscript{1}}, \textbf{Alexandros Karatzoglou\textsuperscript{2}}, \textbf{Bhoomit Vasani\textsuperscript{1}}, \textbf{Shiv Vitaladevuni\textsuperscript{1}}, \\
  \textbf{David Buchaca Prats\textsuperscript{2}}, \textbf{Fernando Morales\textsuperscript{2}}, \textbf{Eva Mohedano Robles\textsuperscript{2}} \\
  \textnormal{Amazon} \\
  \textsuperscript{1}\,\texttt{\{njfn,vbhoomit,shivnaga\}@amazon.com} \\
  \textsuperscript{2}\,\texttt{\{alexkz,dbuchaca,fmalc,evamohe\}@amazon.es}
}
\else
\author{Anjie Fang}
\affiliation{\institution{Amazon}\country{}}
\email{njfn@amazon.com}

\author{Alexandros Karatzoglou}
\affiliation{\institution{Amazon}\country{}}
\email{alexkz@amazon.es}

\author{Bhoomit Vasani}
\affiliation{\institution{Amazon}\country{}}
\email{vbhoomit@amazon.com}

\author{Shiv Vitaladevuni}
\affiliation{\institution{Amazon}\country{}}
\email{shivnaga@amazon.com}

\author{David Buchaca Prats}
\affiliation{\institution{Amazon}\country{}}
\email{dbuchaca@amazon.es}

\author{Fernando Morales}
\affiliation{\institution{Amazon}\country{}}
\email{fmalc@amazon.es}

\author{Eva Mohedano Robles}
\affiliation{\institution{Amazon}\country{}}
\email{evamohe@amazon.es}
\fi

\begin{document}
\maketitle

\begin{abstract}
Generative retrieval and recommendation models decode \emph{semantic IDs}
(SIDs), short code sequences produced by a residual-quantized autoencoder
(RQ-VAE). An RQ-VAE can assign the same SID to several items, including items
unseen during training. These \emph{collisions} can substantially hurt
retrieval, because even a correctly generated SID cannot identify the intended
item. We propose Direct SID
Collision Separation (\dscs), an RQ-VAE training objective that pushes apart the
encodings of items sharing an SID. At high strength on the original path,
\dscs reduces collisions but lowers reconstruction quality and retrieval on
most catalogs. Where retrieval falls, the right SID is generated less often.
One possible explanation is that the collision loss moves
item encodings while the codebooks stay fixed between refits. We therefore
propose Stage-Aware Quantized Residuals (\saqr), where each codebook learns by
gradient from its own residual and so moves with the encodings. With \saqr,
\dscs at low strength reduces collisions while preserving much of \saqr's
reconstruction gain.
Across \PublicCatalogs{} public datasets spanning \RetrievalTasks{} retrieval
task types, \dscs{}+\saqr yields an average relative improvement of
\DsMacroDSRound\% in strict retrieval recall@10 over the original RQ-VAE.
\end{abstract}

\section{Introduction}
Generative retrieval and recommendation retrieve items by generating their
identifiers instead of searching for nearest neighbors of a query
embedding~\cite{tay2022dsi,wang2022nci,rajput2023tiger}. Applications include
document retrieval~\cite{tay2022dsi,wang2022nci} and sequential and industrial
recommendation~\cite{rajput2023tiger,singh2024better,fu2026forge}. Each item is
often represented by a \emph{semantic ID} (SID), a short sequence of discrete
codes assigned by a \emph{tokenizer}. A common tokenizer is a
residual-quantized autoencoder
(RQ-VAE)~\cite{lee2022rqvae,rajput2023tiger}, which encodes an item's content
embedding and quantizes the latent with one codebook per stage. The resulting
hierarchy is intended to give similar items common code prefixes.

We use \emph{catalog} to mean the collection of target items to which the
tokenizer assigns SIDs. These items may be products, movies, passages,
documents or other entities. %
SID retrieval has two steps: a tokenizer assigns an SID to every catalog item,
then a generative model, such as a fine-tuned LLM, generates relevant SIDs that
are mapped back to items. Unlike dense retrieval, this mapping need not be
one-to-one. An RQ-VAE can assign the same SID to multiple items, and an item
unseen during tokenizer training can receive an SID already in use. We call
these cases \emph{collisions}. A correct SID then does not uniquely identify
the intended item. On our collision-heavy catalogs, mapping generated SIDs back
to items loses up to \LostMax\% of upper-bound retrieval recall@10
(\S\ref{sec:collimpact}). This problem is especially relevant to
product catalogs, where many items are variants, such as different colors of
the same product.

Existing systems usually handle collisions after tokenizer training, for
example by appending a disambiguating code~\cite{rajput2023tiger} or applying a
serving-time tie-break. Recent work instead adds collision-repulsion losses
during training~\cite{fang2025hidvae,hu2026quasid,pan2026adasid}. Yet fewer
collisions do not guarantee better retrieval. The generator must first produce
a relevant item's SID (\emph{generation}), which must then map to that item
(\emph{resolution}). Reducing collisions can improve resolution, but moving item
encodings apart can produce less representative codes and hurt generation.
The outcome therefore depends on both the collision loss and the quantizer's
training path.

We study this trade-off with Direct SID Collision Separation (\dscs,
\S\ref{sec:dscs}), a simple loss that pushes apart the encodings of items sharing
an SID. On our in-house rotation-trick baseline (\orig), \dscs reduces
the share of colliding items by up to \RedDvsOMax\% relative to \orig across the
\PublicCatalogs{} public catalogs. At high strength, it lowers reconstruction hit@10 and retrieval recall@10 on most catalogs. Where retrieval recall falls, the
generator produces the right SID less often. A possible explanation is the
codebook update rule on the \orig path. \dscs moves item encodings
at every step, while the codebooks receive no gradient and move only at
periodic $k$-means refits. Consistent with this explanation, \dscs often
scatters near-duplicate items across top-level code groups.

To let the codebooks adapt as the encodings move, we propose Stage-Aware
Quantized Residuals (\saqr, \S\ref{sec:saqr}). \saqr trains each codebook by
gradient from its own stage's residual without changing the tokenizer's forward
computation. It improves reconstruction hit@10 on every public catalog.
A drawback is that \saqr increases collisions in general.
With \saqr, low-strength \dscs reduces collisions, including for unseen items,
while retaining much of \saqr's reconstruction gain
(\S\ref{sec:jointres}). Across \PublicCatalogs{} public datasets spanning
\RetrievalTasks{} retrieval task types, \dscs{}+\saqr yields an average relative
improvement of \DsMacroDSRound\% in strict retrieval recall@10 over \orig{} We assess the paths using
collisions, reconstruction and downstream retrieval together.
Neither method changes the
forward pass, SID length or inference cost.

The contribution of this paper is threefold: (i) we separate generation from
resolution to measure how SID collisions affect downstream generative retrieval
and recommendation (\S\ref{sec:collimpact}); (ii) we propose \dscs, a calibrated
collision-separation objective, and \saqr, a stage-aware quantization training
path, and evaluate their interaction through collisions, reconstruction and
downstream retrieval (\S\ref{sec:method}); and (iii) we evaluate both
methods across \PublicCatalogs{} public datasets spanning \RetrievalTasks{}
retrieval task types, study held-out-item collisions, and trace how collision separation
changes related items' SIDs.
\section{Related Work}
\label{sec:related}
\paragraph{Semantic IDs.}
Early generative retrieval systems DSI and NCI used hierarchical $k$-means
document IDs as retrieval outputs~\cite{tay2022dsi,wang2022nci}.
Hua et al.~\cite{hua2023index} study how item indexing affects recommendation.
TIGER brought RQ-VAE SIDs to sequential
recommendation~\cite{rajput2023tiger}. Later tokenizers incorporate
collaborative signals~\cite{zheng2024lcrec,wang2024letter,zhu2024cost}, train
end to end with the recommender~\cite{liu2025etegrec}, or target industrial
catalogs~\cite{singh2024better,fu2026forge}. ActionPiece merges item-feature
patterns into context-dependent tokens~\cite{hou2025actionpiece}, while OneRec
applies residual $k$-means to aligned multimodal and collaborative
representations~\cite{onerec2025technical}. We isolate the interaction between
quantization paths and collision reduction by changing content-only RQ-VAE
training, complementing these designs.

\paragraph{Collision handling.}
After tokenizer training, TIGER appends a
disambiguating token~\cite{rajput2023tiger}, while LC-Rec forces uniform
assignments at the last code level~\cite{zheng2024lcrec}. During training,
LETTER regularizes code-usage diversity~\cite{wang2024letter}.
CAT-ID$^2$, evaluated on ESCI, combines category constraints with a dispersion
loss that keeps reconstructed documents distinct~\cite{liu2026catid}. WeGR
penalizes overlap between samples' soft code assignments at every
level~\cite{han2026wegr}.

\paragraph{Collision-repulsion losses.}
Losses closest to \dscs repel samples with colliding codes.
HiD-VAE applies a cosine margin to in-batch pairs sharing a full
SID~\cite{fang2025hidvae}. QuaSID uses separate margins for full and
low-Hamming collisions and masks same-item and collaborative-positive
pairs~\cite{hu2026quasid}. AdaSID relaxes repulsion for semantically compatible
pairs and weights it by collision load and training progress~\cite{pan2026adasid}.
\dscs follows HiD-VAE's principle with a Euclidean hinge margin on unit-norm
latents of distinct items sharing a full SID. It excludes identical inputs, mines pairs
over the global data-parallel batch, and calibrates its weight relative to the
tokenizer loss. This representative direct collision loss lets us study the
quantization path's retrieval effects without semantic constraints or additional
pair types. We also measure retrieval recovered by a post hoc unique suffix
(\S\ref{sec:collimpact}).

HiD-VAE's uniqueness loss is tag-free, but its full framework uses hierarchical
tag alignment and prediction~\cite{fang2025hidvae}. Our datasets lack these tags;
generating them adds a separate supervision pipeline, so we omit the full
framework as a baseline. \dscs and \saqr train tokenizers on input embeddings
and item identities alone, without additional ground-truth labels, hierarchical
annotations or tag generation. Avoiding this supervision eases application
across generative retrieval tasks.

\paragraph{Training vector quantizers.}
With discrete assignments, gradient estimators govern encoder and codebook
learning~\cite{bengio2013ste,vandenoord2017vqvae,fifty2025rotation}. Prior work
studies codebook utilization and optimization problems in
straight-through training~\cite{zeghidour2022soundstream,huh2023straightening}.
To track changing encoder outputs, Lee et al.~\cite{lee2022rqvae} update a shared
codebook with exponential moving averages; TIGER uses codebook-fitting and
commitment terms~\cite{rajput2023tiger}. Periodic clustering-based re-estimation
is another approach~\cite{lancucki2020robust}. \orig updates codebooks only at
$k$-means refits. \saqr combines straight-through training, codebook-fitting
terms and detached codes in between-stage residuals, so each codebook learns
from its own residual without later-stage gradients. We study this combined
path's interaction with a collision loss.
\section{Method}
\label{sec:method}

We change two parts of RQ-VAE training. \dscs changes the encoder geometry by
pushing apart items that currently share a complete SID. \saqr changes how
gradients train the quantizer, so that each codebook can adapt to its own
residual. Neither changes nearest-neighbor quantization in the forward pass or
the format of the SID.

\paragraph{Residual quantization.}
An encoder $E$ maps an item embedding $x$ to a unit-norm latent
$h=E(x)\in\mathbb{R}^d$. Let $\{e_{l,k}\}_{k=1}^{K}$ be codebook $l$. Starting
with $r_0=h$, stage $l=1,\ldots,L$ selects
$s_l=\arg\min_k\lVert r_{l-1}-e_{l,k}\rVert^2$. We write
$c_l=e_{l,s_l}$ for the selected code. In the forward pass, the residual becomes
$r_l=r_{l-1}-c_l$, the SID is $s(x)=(s_1,\ldots,s_L)$ and the decoder
reconstructs $\hat x=D(\sum_l c_l)$.

During training, let $q_l$ denote the gradient-carrying tensor whose forward
value is $c_l$. The tokenizer loss is

\ifarr
\begin{equation}
\begin{split}
\mathcal{L}_{\mathrm{base}}&=\lVert x-\hat x\rVert^2+\frac{\beta}{L}\sum_{l=1}^{L}\big(\underbrace{\lVert\sg(r_{l-1})-q_l\rVert^2}_{A_l}\\
&\quad+\alpha\underbrace{\lVert r_{l-1}-\sg(q_l)\rVert^2}_{M_l}\big),
\end{split}
\label{eq:base}
\end{equation}
\else
\begin{equation}
\mathcal{L}_{\mathrm{base}}=\lVert x-\hat x\rVert^2+\frac{\beta}{L}\sum_{l=1}^{L}\big(\underbrace{\lVert\sg(r_{l-1})-q_l\rVert^2}_{A_l}+\alpha\underbrace{\lVert r_{l-1}-\sg(q_l)\rVert^2}_{M_l}\big),
\label{eq:base}
\end{equation}
\fi
where $\sg$ is stop-gradient, $A_l$ is the codebook-fitting term and $M_l$ is
the commitment term. The forward value of Eq.~\eqref{eq:base} is the
same under both quantization paths below; what differs is where its gradients
go.

On our in-house baseline path (\orig), $q_l$ is a rotation-trick
estimate~\cite{fifty2025rotation}. Its forward value is the selected code
$c_l$, but its gradient goes to the incoming residual rather than to $c_l$.
The residuals and decoder input are formed from these estimates. Consequently,
losses at later stages can back-propagate through the earlier estimates into
the encoder, while the codebooks receive no gradient and change only at
$k$-means refits.

\subsection{DSCS: a direct collision loss}
\label{sec:dscs}
Items with the same complete SID select the same code at every stage and
therefore have the same quantized latent. A loss on that latent cannot move the
items apart independently. \dscs instead repels their continuous, unit-norm
encoder latents, following recent collision-repulsion
objectives~\cite{fang2025hidvae,hu2026quasid,pan2026adasid}.

For a training batch $\mathcal{B}$, let the eligible colliding pairs be
\ifarr
\[
\begin{aligned}
\mathcal{P}=\{(a,b):\;&a<b,\ \mathrm{id}_a\ne\mathrm{id}_b,\ x_a\ne x_b,\\
&s(x_a)=s(x_b)\}.
\end{aligned}
\]
\else
\[
\mathcal{P}=\{(a,b):a<b,\ \mathrm{id}_a\ne\mathrm{id}_b,\ x_a\ne x_b,\
s(x_a)=s(x_b)\}.
\]
\fi
Each pair appears once. We exclude repeated rows of the same item and different
items with identical input embeddings: a deterministic encoder maps identical
inputs to the same latent, so \dscs cannot separate them. The loss is
\ifarr
\begin{equation}
\begin{split}
\mathcal{L}_{\mathrm{DSCS}}
&=\frac{1}{\max(1,|\mathcal{P}|)}
\sum_{(a,b)\in\mathcal{P}}\\
&\quad\big[m-\lVert h_a-h_b\rVert\big]_+,\qquad m\in(0,2],
\end{split}
\label{eq:dscs}
\end{equation}
\else
\begin{equation}
\mathcal{L}_{\mathrm{DSCS}}=\frac{1}{\max(1,|\mathcal{P}|)}\sum_{(a,b)\in\mathcal{P}}\big[m-\lVert h_a-h_b\rVert\big]_+,\qquad m\in(0,2],
\label{eq:dscs}
\end{equation}
\fi
The maximum distance is two because the latents have unit norm. The loss is
zero without an eligible pair; otherwise, it pushes each pair apart until its
distance reaches $m$. A pair also stops contributing once its assignment
differs at any stage, because it no longer shares an SID. We treat the hard
assignments used to form $\mathcal{P}$ as constants during back-propagation.
Gradients pass only through $\lVert h_a-h_b\rVert$, so \dscs updates the
encoder, not the codebooks or decoder.

\paragraph{Calibrating the loss weight.}
Let $\mathcal{L}_{\mathrm{path}}$ denote the tokenizer loss of the active path:
$\mathcal{L}_{\mathrm{base}}$ for \orig and
$\mathcal{L}_{\mathrm{SAQR}}$ for \saqr. We train with
$\mathcal{L}_{\mathrm{path}}+\lambda\mathcal{L}_{\mathrm{DSCS}}$. Since the
loss scales vary across catalogs and paths, $\rho$ sets the typical \dscs
contribution relative to the path loss. On batches with eligible pairs, we set
\[
\lambda_0=\rho\,
\frac{\mathrm{median}(\mathcal{L}_{\mathrm{path}})}
{\mathrm{median}(\mathcal{L}_{\mathrm{DSCS}})}.
\]
To prevent \dscs from dominating high-loss batches, we cap its contribution.
If $Q_{0.95}$ is the empirical 95th percentile over the same batches, then
$\lambda=\min\{\lambda_0,\,
0.5/Q_{0.95}(\mathcal{L}_{\mathrm{DSCS}}/\mathcal{L}_{\mathrm{path}})\}$.
We use $\rho$ to set the initial loss weight, then cap it so that the weighted
\dscs loss is at most half the tokenizer loss in at least 95\% of calibration
batches. Section~\ref{sec:setup} gives the calibration
checkpoint and the evaluated $\rho$ values.

\paragraph{How collision separation can affect reconstruction and grouping.}
On the \orig path, \dscs moves the encoder latents while the codebooks remain
fixed between $k$-means refits. A latent can cross a code boundary, and an
early-stage change can break the shared semantic prefix of similar items. The
next refit may preserve this rearranged geometry. Collisions can therefore
fall while reconstruction and semantic grouping worsen. We examine these
changes in \S\ref{sec:dscsres}.

\subsection{SAQR: Stage-Aware Quantized Residuals}
\label{sec:saqr}
\saqr keeps the same hard nearest-neighbor assignments and forward values at
fixed parameters, but changes their gradient paths. In place of the \orig
rotation estimates, it uses
\begin{equation}
\begin{split}
q_l&=c_l=e_{l,s_l},\qquad r_l=r_{l-1}-\sg(q_l),\\
z&=h+\sg\big(\textstyle\sum_l q_l-h\big),\qquad \hat x=D(z).
\end{split}
\label{eq:saqr}
\end{equation}
We write $\mathcal{L}_{\mathrm{SAQR}}$ for Eq.~\eqref{eq:base} computed with
these definitions. The three changes have separate roles.

(i)~\emph{Raw selected codes.} Because $q_l$ is the selected codebook vector,
the fitting term $A_l$ moves that vector toward the residuals assigned to it.
The commitment term $M_l$ instead updates the encoder toward the selected
codes.

(ii)~\emph{Detached code subtraction.} Stage $l$ still quantizes residual
left by earlier stages in forward pass. In back-propagation, however, the
subtracted codes are constants. Later-stage losses can still update the shared
encoder through $r_l$, but they cannot update an earlier codebook. Each
codebook therefore receives gradient only from its own fitting term $A_l$.

(iii)~\emph{One straight-through decoder input.} The forward value of $z$ is
the quantized latent $\sum_l q_l$, while its derivative with respect to $h$ is
the identity~\cite{bengio2013ste}. The reconstruction loss therefore trains
the encoder directly and trains the decoder normally; it does not send gradient to
the codebooks.

\saqr combines established straight-through and codebook-fitting
components~\cite{vandenoord2017vqvae,rajput2023tiger} with the stage-specific
gradient routing defined in Eq.~\eqref{eq:saqr}. Detached code subtraction
restricts each codebook's gradient to its own fitting term. The path adds no
regularizer. Both paths retain $k$-means refits; \saqr also lets selected
codebook vectors adapt by gradient between refits.

\subsection{DSCS on the SAQR path}
\label{sec:joint}
The two methods combine by addition:
\[
\mathcal{L}_{\mathrm{joint}}
=\mathcal{L}_{\mathrm{SAQR}}
+\lambda\mathcal{L}_{\mathrm{DSCS}}.
\]
Both terms use the same forward pass and the same hard SIDs. \dscs uses those
SIDs only to identify colliding pairs and still updates only the encoder.
Separately, $\mathcal{L}_{\mathrm{SAQR}}$ updates each selected codebook vector
through its own fitting term. Thus, \saqr does not make the \dscs gradient act
on the codebooks; it gives the codebooks their own gradient signal while
\dscs moves the encoder. Our hypothesis is that this faster adaptation can
separate collisions with less damage to reconstruction and to shared semantic
prefixes.
\section{Experimental Setup}
\label{sec:setup}

\paragraph{Datasets and tasks.}
We use \PublicCatalogs{} public catalogs spanning three orders of
magnitude and covering \RetrievalTasks{} retrieval tasks.
\emph{Next-item recommendation} uses the 10K most frequent movies from
MovieLens-32M~\cite{harper2015movielens} (3,000 test users) and
AL-GR-Tiny~\cite{fu2026forge} (25M items; 28,953 requests). MovieLens
uses Qwen3-Embedding-0.6B item embeddings~\cite{zhang2025qwen3embed};
AL-GR uses its released multimodal features. \emph{Product search} uses
ESCI-US~\cite{reddy2022esci} (482K products
) and T5-base product embeddings~\cite{raffel2020t5}.
\emph{Passage retrieval} uses the MS MARCO 1M
subset~\cite{nguyen2016msmarco,jin2024lmindexer} (1M passages; 6,714 queries)
and its released BERT embeddings~\cite{jin2024lmindexer}.
\emph{Document retrieval} uses NQ320K~\cite{kwiatkowski2019nq,jin2024lmindexer}, where \NqDocuments{} Wikipedia articles are encoded with
Qwen3-Embedding-8B~\cite{zhang2025qwen3embed}.  Appendix~\ref{app:hparams} summarizes
the datasets.

\paragraph{Experimental design.}
We compare two quantization paths (\orig and \saqr) at three \dscs settings
(off, low strength, and high strength). O and S denote the paths without
\dscs. D and D+S denote the corresponding paths with \dscs.

\paragraph{RQ-VAE training.}
Within a dataset, all approaches use the same input embeddings, architecture,
optimization and training schedule. They differ only in the quantization
path and \dscs setting. Both paths use mini-batch $k$-means codebook refits
every \RqvaeRefitEpochs{} epochs after warm-up. We choose this interval as a
practical balance between clustering overhead and tokenizer performance.
Our preliminary tuning suggested that very frequent refits could hurt
performance while increasing clustering cost. We keep the interval fixed in
the reported comparisons. Appendix~\ref{app:hparams} gives the exact architecture
and training settings. We evaluate the final-epoch weights for
\MainConfigurations{} configurations on each of the \PublicCatalogs{} public catalogs.
Repeating each configuration with \TokenizerSeeds{} tokenizer seeds gives
\MainRqvaeRuns~full-catalog RQ-VAE training runs.

\paragraph{\dscs settings.}
We use $\rho = \DscsRhoLow$ for low strength and $\rho = \DscsRhoHigh$ for high strength.
Appendix~\ref{app:hparams} gives the margin values, the calibrated $\lambda$ for each
catalog and path, and the calibration checkpoint. The weights follow the rule
in \S\ref{sec:dscs}.

\paragraph{Unseen items.}
To test collisions on new items, we train \MainConfigurations{} configurations on an 80\% item
split and test the tokenizers on the remaining 20\%.

\paragraph{Generative retrieval.}
We fine-tune Qwen3-0.6B~\cite{yang2025qwen3} once per trained tokenizer,
for \MainRqvaeRuns{} SFT runs in total.
We generate SIDs with trie-constrained decoding~\cite{decao2021genre}.
Appendix~\ref{app:hparams} gives the training and decoding settings.

\paragraph{RQ-VAE metrics.}
We use collision rate and reconstruction hit@10 to assess RQ-VAE training
quality.
\emph{Colliding items} is the share of catalog items whose SID is shared with
another item. \emph{Unseen colliding items} is the share of held-out items whose
SID is shared with any other item in the full catalog. \emph{Reconstruction hit@10}
(\emph{hit@10} for short) is the share of items whose input embedding is among
the ten nearest neighbors of its reconstruction.
These metrics depend on both the trained tokenizer and the geometry of the
input embeddings. Even accurate reconstruction may not yield good retrieval
if the input embeddings poorly capture task relevance. SID
collisions can distort retrieval evaluation~\cite{zhu2024cost,zhang2026faithful}.
We therefore also use the retrieval metrics below to assess downstream
performance.

\paragraph{Retrieval metrics.}
All retrieval metrics use the ten decoded SIDs. \emph{Upper-bound retrieval
recall@10} (\emph{upper recall@10}) credits relevant items whose SID is decoded,
regardless of which member is returned. \emph{Strict retrieval recall@10}
(\emph{recall@10}), our main metric, maps each SID to its first member in the
dataset's original catalog order and counts only relevant returned items.
For each query, recall@10 is the number of relevant items returned divided
by the total number of relevant items for that query. Upper recall@10 uses
the same denominator.
For the same decoded SIDs, upper recall@10 bounds recall@10 from above, but
can also increase with collisions~\cite{zhang2026faithful}. \emph{Resolution} is recall@10 divided by upper recall@10.
\emph{Collision cost}, the share lost during SID resolution, is one minus
resolution.
\section{Results}
\label{sec:results}

\begin{table}[t]
\caption{Collision cost under \orig{}
$^\ast$The original recall gap is too small to estimate recovery reliably.}
\label{tab:coll}
\footnotesize
\setlength{\tabcolsep}{3.2pt}
\begin{fitbox}\begin{tabular}{@{}lrccccc@{}}
\toprule
& & Colliding & \multicolumn{2}{c}{Retrieval} & Cost & Recovered\\
\cmidrule(lr){4-5}
Dataset & Items & items (\%) & \shortstack{upper\\recall@10} & recall@10 & (\%) & (\%)\\
\midrule
MovieLens-32M & 10K & 1.4 & 0.1130 & 0.1130 & 0 & --$^\ast$ \\
NQ320K & 110K & 0.4 & 0.2778 & 0.2762 & 1 & --$^\ast$ \\
ESCI & 482K & 8.9 & 0.0288 & 0.0194 & 33 & 11 \\
MS MARCO & 1.0M & 0.9 & 0.0267 & 0.0254 & 5 & --$^\ast$ \\
AL-GR & 25.0M & 29.2 & 0.0308 & 0.0189 & 39 & 36 \\
\bottomrule
\end{tabular}\end{fitbox}
\end{table}

\subsection{What collisions cost}
\label{sec:collimpact}

With \orig, collisions cost \LostESCI\% of upper recall@10 on ESCI and
\LostAL\% on AL-GR (Table~\ref{tab:coll}). This is recall lost after the
generator has already reached a relevant SID. The ESCI examples in
\S\ref{sec:qualitative} show how the resolver can return a different variant
when similar products share that SID.

We test how much of that gap a unique suffix recovers by appending each
item's rank within its collision group as a sixth code and retraining the
generator. \emph{Recovered} is the recall@10 gain as a share of the
original gap. The suffix lets each complete SID identify one item and adds
another code for the generator to predict. It recovers only part of the
gap on ESCI and AL-GR, where the gain can be measured reliably
(Table~\ref{tab:coll}). Retraining also changes SID generation, so the
recovered share measures the net retrieval gain rather than an isolated
improvement in resolution.

Collisions can therefore hurt retrieval even when the generator produces a
relevant SID. Adding a unique suffix removes SID ambiguity but recovers only
part of the lost recall. We next compare \dscs on the \orig and \saqr paths
using recall@10 to evaluate SID generation and item resolution together.

Our target setting requires preserving the existing SID length and serving
interface. We therefore use suffix expansion only as a diagnostic of collision
cost, while comparing training methods that retain the original SID format.

\subsection{\dscs on the original path}
\label{sec:dscsres}

\ifarr
\begin{table*}[!tbp]
\else
\begin{table*}[t]
\fi
\caption{RQ-VAE collision rates on full catalogs and held-out items.}
\label{tab:tok}
\footnotesize
\setlength{\tabcolsep}{2.8pt}
\begin{fitbox}\begin{tabular}{@{}lr cccccc cccccc@{}}
\toprule
& & \multicolumn{6}{c}{Colliding items (\%) $\downarrow$} & \multicolumn{6}{c}{Unseen colliding items (\%) $\downarrow$}\\
\cmidrule(lr){3-8}\cmidrule(l){9-14}
Dataset & Items & O & D$_{\rho=\DscsRhoLow}$ & D$_{\rho=\DscsRhoHigh}$ & S & D$_{\rho=\DscsRhoLow}$+S & D$_{\rho=\DscsRhoHigh}$+S & O & D$_{\rho=\DscsRhoLow}$ & D$_{\rho=\DscsRhoHigh}$ & S & D$_{\rho=\DscsRhoLow}$+S & D$_{\rho=\DscsRhoHigh}$+S\\
\midrule
MovieLens-32M & 10K & 1.4 & 0.1 & 0.1 & \textbf{0.0} & \textbf{0.0} & \textbf{0.0} & 1.9 & \textbf{0.0} & 2.5 & \textbf{0.0} & \textbf{0.0} & \textbf{0.0} \\
NQ320K & 110K & 0.4 & \textbf{0.3} & \textbf{0.3} & 0.6 & 0.6 & 0.5 & \textbf{0.3} & \textbf{0.3} & \textbf{0.3} & 0.5 & 0.4 & 0.4 \\
ESCI & 482K & 8.9 & 7.0 & \textbf{5.0} & 9.4 & 8.8 & 7.5 & 9.2 & 7.6 & \textbf{5.9} & 9.3 & 8.7 & 7.5 \\
MS MARCO & 1.0M & 0.9 & \textbf{0.6} & \textbf{0.6} & 0.9 & 0.7 & \textbf{0.6} & 0.9 & 0.7 & \textbf{0.6} & 0.9 & 0.7 & \textbf{0.6} \\
AL-GR & 25.0M & 29.2 & 6.1 & \textbf{3.6} & 21.1 & 18.9 & 16.2 & 28.1 & 12.5 & \textbf{5.7} & 21.0 & 19.9 & 14.8 \\
\bottomrule
\end{tabular}\end{fitbox}
\end{table*}

\paragraph{Fewer collisions.}
Both strengths reduce full-catalog collisions on every catalog
(Table~\ref{tab:tok}).\footnote{All scores in Tables~\ref{tab:tok}, \ref{tab:recon}
and~\ref{tab:down} are means over \TokenizerSeeds{} tokenizer seeds for each
configuration.}
At high strength, \dscs reduces colliding items by
\RedDvsOMin--\RedDvsOMax\% relative to O. Its effect on unseen items varies by catalog,
with reductions of \UnseenRedDMin--\UnseenRedDMax\% on ESCI, MS MARCO and AL-GR.

\ifarr
\begin{table}[!tbp]
\else
\begin{table}[t]
\fi
\caption{RQ-VAE hit@10.}
\label{tab:recon}
\footnotesize
\setlength{\tabcolsep}{1.8pt}
\begin{fitbox}\begin{tabular}{@{}lcccccc@{}}
\toprule
Dataset & O & D$_{\rho=\DscsRhoLow}$ & D$_{\rho=\DscsRhoHigh}$ & S & D$_{\rho=\DscsRhoLow}$+S & D$_{\rho=\DscsRhoHigh}$+S\\
\midrule
MovieLens-32M & 0.020 & 0.298 & 0.275 & 0.585 & \textbf{0.623} & 0.594 \\
NQ320K & 0.829 & 0.832 & 0.832 & \textbf{0.835} & 0.833 & 0.833 \\
ESCI & 0.824 & 0.777 & 0.728 & \textbf{0.872} & 0.867 & 0.861 \\
MS MARCO & 0.769 & 0.767 & 0.757 & \textbf{0.817} & 0.814 & 0.809 \\
AL-GR & 0.252 & 0.087 & 0.027 & \textbf{0.440} & 0.400 & 0.291 \\
\bottomrule
\end{tabular}\end{fitbox}
\end{table}

\paragraph{Lower hit@10.}
High-strength \dscs lowers hit@10 on most catalogs, with the largest
drop on AL-GR (Table~\ref{tab:recon}). Low strength gives higher hit@10
than high strength on most catalogs. MovieLens and NQ320K are exceptions to
the reconstruction loss, with both D strengths above O.

\ifarr
\begin{table*}[!tbp]
\else
\begin{table*}[t]
\fi
\caption{Retrieval recall@10.}
\label{tab:down}
\footnotesize
\setlength{\tabcolsep}{2.4pt}
\begin{fitbox}\begin{tabular}{@{}lcccccc@{}}
\toprule
Dataset & O & D$_{\rho=\DscsRhoLow}$ & D$_{\rho=\DscsRhoHigh}$ & S & D$_{\rho=\DscsRhoLow}$+S & D$_{\rho=\DscsRhoHigh}$+S\\
\midrule
MovieLens-32M & 0.1130 & 0.1143 (\ensuremath{+}1.2\%) & 0.1107 (\ensuremath{-}2.6\%) & 0.1177 (\ensuremath{+}4.1\%) & 0.1233 (\ensuremath{+}9.1\%) & 0.1147 (\ensuremath{+}1.5\%) \\
NQ320K & 0.2762 & 0.2301 (\ensuremath{-}16.7\%) & 0.2770 (\ensuremath{+}0.3\%) & 0.3511 (\ensuremath{+}27.1\%) & 0.3443 (\ensuremath{+}24.6\%) & 0.3100 (\ensuremath{+}12.2\%) \\
ESCI & 0.0194 & 0.0158 (\ensuremath{-}18.1\%) & 0.0155 (\ensuremath{-}19.8\%) & 0.0214 (\ensuremath{+}10.4\%) & 0.0234 (\ensuremath{+}20.7\%) & 0.0209 (\ensuremath{+}7.8\%) \\
MS MARCO & 0.0254 & 0.0255 (\ensuremath{+}0.5\%) & 0.0240 (\ensuremath{-}5.4\%) & 0.0313 (\ensuremath{+}23.4\%) & 0.0328 (\ensuremath{+}29.3\%) & 0.0306 (\ensuremath{+}20.6\%) \\
AL-GR & 0.0189 & 0.0138 (\ensuremath{-}27.3\%) & 0.0100 (\ensuremath{-}47.1\%) & 0.0215 (\ensuremath{+}13.5\%) & 0.0223 (\ensuremath{+}17.8\%) & 0.0207 (\ensuremath{+}9.3\%) \\
\midrule
Average & 0.0906 & \ensuremath{-}12.1\% & \ensuremath{-}14.9\% & \ensuremath{+}15.7\% & \ensuremath{+}20.3\% & \ensuremath{+}10.3\% \\
\bottomrule
\end{tabular}\end{fitbox}
\end{table*}

\paragraph{Retrieval loss on most catalogs.}
At high strength, recall@10 falls on
most catalogs (Table~\ref{tab:down}), significantly on
ESCI (\DPvalESCI) and AL-GR (\DPvalAL), where the drop in upper recall@10
outweighs the resolution gain.
On ESCI, high-strength D lowers upper recall@10 from \SidESCIO{} to
\SidESCID{} while improving resolution from \ResolutionESCIO\% to
\ResolutionESCID\%. On AL-GR, upper recall@10 falls from \SidALO{} to
\SidALD{} while resolution improves from \ResolutionALO\% to
\ResolutionALD\%.

The largest retrieval drop occurs on AL-GR, where reconstruction also degrades
most.
Lowering the strength to $\rho=\DscsRhoLow$ reduces the average retrieval drop.
Across the \PublicCatalogs{} public catalogs, recall@10 changes by
\DsMacroDLow\% relative to O at low strength and \DsMacroDHigh\% at high strength.
NQ320K is an exception to the benefit of lowering the strength. Low-strength
D has lower recall@10 than high-strength D, although their hit@10 is similar. Collision reduction and reconstruction therefore need to
be judged together with retrieval on each catalog.

\subsection{The SAQR path}
\label{sec:saqrres}

\paragraph{Higher hit@10, but collisions increase.}
\saqr raises hit@10 on every catalog, with the largest gains on MovieLens
and AL-GR (Table~\ref{tab:recon}). A drawback is that it increases both
full-catalog and unseen-item collision rates on NQ320K and ESCI relative to O.
On AL-GR, collision rates fall relative to O but remain substantial
(Table~\ref{tab:tok}). Better reconstruction therefore does not ensure
distinct SIDs. On MovieLens, \orig already has few
full-catalog collisions despite low hit@10. S has no
full-catalog or unseen-item collisions in the reported MovieLens comparisons.
Separately, the \orig path has later-codebook collapse in \MLHoCollapsedO{}
of \MLHoTried{} held-out training runs, which use a different item split from
the full-catalog comparison.

\paragraph{Retrieval.}
\saqr raises recall@10 by
\DsMacroS\% on average (Table~\ref{tab:down}). The gain over O is
significant on MS MARCO (\SPvalMS) and AL-GR (\SPvalAL). On NQ320K and ESCI,
recall@10 rises despite higher collision rates. Thus, collision reduction
alone does not explain S's retrieval gains, and higher hit@10 and recall@10
do not ensure fewer collisions. We next test whether adding
\dscs reduces collisions while retaining these reconstruction and retrieval
gains.

\subsection{\dscs on the \saqr path}
\label{sec:jointres}

\paragraph{Collision reduction and reconstruction.}
At $\rho=\DscsRhoLow$, D+S reduces full-catalog and unseen-item collisions
relative to S on ESCI, MS MARCO and AL-GR (Table~\ref{tab:tok}). On NQ320K,
the reported full-catalog rate is similar to S and the unseen rate is lower.
Its hit@10 stays above O and
same-strength D on every catalog (Table~\ref{tab:recon}). On ESCI, adding
low-strength \dscs to S lowers the collision rate from \CollESCIS\% to
\CollESCIDS\% while hit@10 changes from \ReconESCIS{} to \ReconESCIDS{}.
Relative to O, D+S reduces
unseen-item collisions by \UnseenRedDSvsOMin--\UnseenRedDSvsOMax\% on ESCI,
MS MARCO and AL-GR. On NQ320K, its unseen collision rate lies between O and S.
Raising $\rho$ to $\DscsRhoHigh$ removes more full-catalog collisions wherever
they remain, while lowering hit@10 on most catalogs. 

\paragraph{Better retrieval at low strength.}
Low-strength D+S gives the highest recall@10 on most catalogs in
Table~\ref{tab:down}. Across the \PublicCatalogs{} public
catalogs, the average
relative gains over O are \DsMacroDSLow\% at low strength, \DsMacroS\% for S
alone, and \DsMacroDSHigh\% at high strength (Table~\ref{tab:down}).
\saqr alone thus accounts for much of the joint gain over O.
The extra collision reduction at high strength comes with lower recall@10
than S or low-strength D+S on every catalog. Low-strength D+S improves
recall@10 over O on every catalog, while its gain over S varies across
catalogs. The results therefore support a gain over O more broadly than a
retrieval advantage over S alone.

\saqr alone generally produces higher SID collision rates than
\dscs{}+\saqr. This is a practical limitation for growing catalogs:
newly added items may receive SIDs already in use, so even a correctly
generated SID cannot uniquely identify the intended item. Adding \dscs
reduces this ambiguity while retaining much of \saqr's reconstruction
and retrieval gains.

The suffix study in \S\ref{sec:collimpact} shows that making SIDs unique
recovers only part of the original recall gap. 
D+S retains the existing SID length, so it fits production systems that
cannot add an extra code at serving time.

\subsection{Qualitative analysis}
\label{sec:qualitative}

\ifarr
\begin{table*}[!tbp]
\else
\begin{table*}[t]
\fi
\caption{Collision pairs from NQ320K and MS MARCO.}
\label{tab:pairs-nq-ms}
\footnotesize
\setlength{\tabcolsep}{3pt}
\renewcommand{\arraystretch}{0.85}
\begin{fitbox}\begin{tabular}{@{}l>{\raggedright\arraybackslash}p{3.1cm}>{\raggedright\arraybackslash}p{3.1cm}c>{\raggedright\arraybackslash}p{3.1cm}>{\raggedright\arraybackslash}p{3.1cm}c@{}}
\toprule
\multicolumn{7}{@{}l}{\textbf{NQ320K}}\\[3pt]
Approach & A: Governor (device) & B: Centrifugal governor & Shared & A: Dr.\ Seuss' How the Grinch Stole Christmas (2000 film) & B: How the Grinch Stole Christmas (2000 film) & Shared \\
\midrule
O & \texttt{24-100-249-193-80} & \texttt{24-100-249-193-80} & 5 & \texttt{96-141-240-174-75} & \texttt{96-141-240-174-75} & 5 \\
D$_{\rho=0.05}$ & \texttt{56-229-115-248-101} & \texttt{56-109-115-63-118} & 1 & \texttt{91-175-191-197-231} & \texttt{91-175-191-197-231} & 5 \\
D$_{\rho=0.2}$ & \texttt{151-232-43-225-151} & \texttt{151-150-90-114-221} & 1 & \texttt{103-14-36-130-2} & \texttt{103-14-36-130-94} & \textbf{4} \\
S & \texttt{24-194-255-118-221} & \texttt{24-194-152-152-106} & 2 & \texttt{178-92-98-101-242} & \texttt{178-92-98-101-242} & 5 \\
D$_{\rho=0.05}$+S & \texttt{4-104-227-198-16} & \texttt{4-104-12-36-164} & 2 & \texttt{185-255-89-132-124} & \texttt{185-255-89-132-124} & 5 \\
D$_{\rho=0.2}$+S & \texttt{95-116-148-19-131} & \texttt{95-116-148-173-50} & \textbf{3} & \texttt{230-213-31-38-190} & \texttt{230-213-31-38-164} & \textbf{4} \\
\midrule
\multicolumn{7}{@{}l}{\textbf{MS MARCO}}\\[3pt]
Approach & A: ``Before you can open a UNP file\ldots'' (file-extension help page) & B: ``Before you can open a DXF file\ldots'' (file-extension help page) & Shared & A: ``Synonyms of benign\ldots'' (Collins thesaurus page) & B: ``Sweetwater definition\ldots'' (Collins dictionary page) & Shared \\
\midrule
O & \texttt{70-92-170-63-56} & \texttt{70-92-170-63-56} & 5 & \texttt{131-183-146-165-65} & \texttt{131-183-146-165-65} & 5 \\
D$_{\rho=0.05}$ & \texttt{161-233-131-200-44} & \texttt{149-238-159-20-213} & 0 & \texttt{26-175-130-135-29} & \texttt{26-89-130-209-232} & 1 \\
D$_{\rho=0.2}$ & \texttt{222-219-222-57-164} & \texttt{222-219-208-57-162} & 2 & \texttt{50-168-73-77-22} & \texttt{50-213-89-77-175} & 1 \\
S & \texttt{213-146-196-190-149} & \texttt{213-56-98-190-33} & 1 & \texttt{119-239-22-35-9} & \texttt{119-239-22-63-9} & \textbf{3} \\
D$_{\rho=0.05}$+S & \texttt{3-20-140-162-48} & \texttt{3-20-140-80-48} & \textbf{3} & \texttt{60-50-107-81-89} & \texttt{60-50-107-102-254} & \textbf{3} \\
D$_{\rho=0.2}$+S & \texttt{239-53-196-79-160} & \texttt{239-53-126-79-96} & 2 & \texttt{144-82-97-215-86} & \texttt{60-78-14-32-55} & 0 \\
\bottomrule
\end{tabular}\end{fitbox}
\end{table*}

\paragraph{Distinct SIDs with shared prefixes.}
The MS MARCO passages about opening UNP and DXF files in
Table~\ref{tab:pairs-nq-ms} use the same template for different file types.
O gives them the same full SID, losing the distinction between the files.
At low strength, D separates the passages at the first code. D+S separates
them later and retains a longer shared prefix than S. The full SIDs
distinguish the passages while the common prefix keeps their similar content
in the same top-level group. This illustrates how collision separation can
preserve a shared group.

The NQ320K \emph{Governor (device)} and \emph{Centrifugal governor} entries
show the same pattern. D+S gives them distinct SIDs with a longer common
prefix than D at either strength. The \emph{Grinch} entries show a remaining
collision. They share a full SID under S and D+S at low strength. At high
strength, D+S distinguishes them at the final code. Across catalogs, D+S
has lower average recall@10 at high strength than at low strength
(\S\ref{sec:jointres}).
The Collins entries in MS MARCO also show the importance of strength.
Low-strength D+S preserves a shared prefix, while high strength splits them
at the first code.
Here, \emph{Shared} counts common leading codes. We selected pairs that
collide under O and that at least one D+S strength separates with a long
shared prefix. The selection favors late splits, so the examples illustrate
possible behavior. Appendix~\ref{app:sid-structure} reports more detailed study of separation and
splits at the first code among pairs that collide under O.

\ifarr
\begin{table*}[!tbp]
\else
\begin{table*}[t]
\fi
\caption{Top-ranked ESCI products and their SIDs.}
\label{tab:examples-main}
\footnotesize
\setlength{\tabcolsep}{4pt}
\begin{fitbox}\begin{tabular}{@{}lllc@{}}
\toprule
Approach & Returned product & Returned SID & \shortstack{Products\\with SID}\\
\midrule
\multicolumn{4}{@{}l}{Query: \textit{echo show}}\\
O & Echo Dot (3rd gen.), heather gray & \texttt{239-217-96-11-56} & 5 \\
D$_{\rho=0.05}$ & Echo Show 5, charcoal & \texttt{103-161-118-86-215} & 3 \\
D$_{\rho=0.2}$ & Echo Dot with clock, twilight blue & \texttt{85-52-11-27-104} & 1 \\
S & Echo (3rd gen.), sandstone & \texttt{133-8-210-51-248} & 2 \\
D$_{\rho=0.05}$+S & Echo Show 5, sandstone & \texttt{51-188-170-227-130} & 1 \\
D$_{\rho=0.2}$+S & Echo Dot with clock, twilight blue & \texttt{47-207-239-222-145} & 1 \\
\midrule
\multicolumn{4}{@{}l}{Query: \textit{curtain rod tension nickel}}\\
O & Curtain rod, round finials, dark bronze & \texttt{182-17-248-229-136} & 4 \\
D$_{\rho=0.05}$ & Wall curtain rod, urn finials, nickel & \texttt{20-183-85-91-133} & 3 \\
D$_{\rho=0.2}$ & Curtain rod, round finials, black & \texttt{243-219-68-131-96} & 2 \\
S & Blackout curtain rod, 30--48 in., nickel & \texttt{59-88-140-236-48} & 1 \\
D$_{\rho=0.05}$+S & Curtain rod, cap finials, brushed nickel & \texttt{187-91-232-68-118} & 1 \\
D$_{\rho=0.2}$+S & Curtain rod, round finials, dark bronze & \texttt{145-13-122-39-16} & 6 \\
\bottomrule
\end{tabular}\end{fitbox}
\end{table*}

\paragraph{Model outputs for example queries.}
In ESCI product search, the input is a query and the output is a list of
products.
The two example queries in Table~\ref{tab:examples-main} were manually
created to resemble ESCI product-search queries and were not taken from
ESCI. We run the trained models on these queries and map each approach's
top-ranked SID to its first catalog member.
The last column counts products with the returned SID. These examples
illustrate model behavior; the test-set retrieval comparison is reported in
Table~\ref{tab:down}.

For \emph{echo show}, O returns a heather gray Echo Dot. D at low strength
returns a charcoal Echo Show, while low-strength D+S returns a sandstone
Echo Show with a unique SID. S returns a sandstone Echo speaker. At high
strength, both D and D+S return an Echo Dot with clock, each with a unique
SID. A unique SID identifies one product, but does not establish that the
product matches the query.

For \emph{curtain rod tension nickel}, O returns a dark bronze rod with round
finials. Low-strength D+S returns a brushed nickel rod with cap finials,
while S returns a nickel blackout curtain rod. At high strength, D+S returns
the dark bronze rod with round finials. Its returned SID is shared by more
products than O's for this query. A lower catalog collision rate can
therefore leave individual SIDs ambiguous.

These examples illustrate why collision reduction alone cannot ensure better
retrieval, as observed for
D at high strength in \S\ref{sec:dscsres} and for D+S at high strength in
\S\ref{sec:jointres}.

Our evaluation spans \PublicCatalogs{} public catalogs with
\SmallestCatalogSize{} to \LargestCatalogSize{} items. The \RetrievalTasks{}
tasks are next-item recommendation, product search, passage retrieval and
document retrieval. Across these scales and tasks, \saqr improves
reconstruction and recall@10 over \orig{}
These reconstruction and retrieval gains can come with increased collision
rates. Adding \dscs to this path at
low strength lowers collisions on most catalogs while retaining gains over O
in both metrics.

\ifarr\else\FloatBarrier\fi
\subsection{Practical recommendations}
\label{sec:recipe}
\noindent Choose the path and collision strength using full-catalog and
unseen-item collision rates, hit@10 and recall@10 on the target catalog.
\textbf{(i) Prefer low-strength \dscs{}+\saqr} when collision control matters,
especially for growing catalogs. Reducing unseen-item collisions is useful
even when the extra recall@10 gain over \saqr is small.
\textbf{(ii) Consider \saqr alone} when its retrieval performance is competitive
and the system can tolerate collisions involving both existing and newly
added items.
\textbf{(iii) Use \dscs on the \orig path cautiously.} Consider it only when
the quantization path cannot be changed and collision reduction is more
important than retrieval. 
\section{Conclusion}
\label{sec:conclusion}
We studied semantic-ID collisions in RQ-VAE tokenizers and how to reduce them
during training. On collision-heavy catalogs, they cost up to \LostMax\% of
upper recall@10 because the right SID can point to several items. Across
\PublicCatalogs{} public datasets spanning \RetrievalTasks{} retrieval task
types, a direct collision loss
(\dscs) at high strength removes \RedDvsOMin--\RedDvsOMax\% of colliding items, but on our
\orig baseline, it often separates
near-duplicates high in the code hierarchy. 
Reconstruction and retrieval performance fall on most catalogs.
Training each codebook by gradient on its own residual (\saqr) raises hit@10
on every catalog and improves average recall@10. These reconstruction and
retrieval gains can come with increased collision rates. With \saqr,
low-strength \dscs reduces collisions on most catalogs while retaining
reconstruction and retrieval gains over \orig{} The average relative
recall@10 gains are \DsMacroSRound\% for \saqr alone and
\DsMacroDSRound\% for low-strength \dscs{}+\saqr.

\section*{Limitations}
Our goal is to study how the collision objective and quantization path
interact within a shared implementation. We keep the architecture and training
recipe fixed within each dataset and use final-epoch weights. The public study
uses a fixed code grid. We do not systematically evaluate grid
shape, latent or model capacity, refit schedule, training length, checkpoint,
or the interaction between margin $m$ and weight $\rho$. GPU constraints
limit $\rho$ to low and high settings and each configuration to
\TokenizerSeeds{} tokenizer seeds. Broader tuning and more runs could change
the trade-offs and better estimate their variance; these are therefore
controlled comparisons, not best-achievable RQ-VAE results.
We evaluate \saqr's gradient choices together, so the comparisons do not
isolate their individual contributions.

Each catalog uses one input embedding representation. Its task relevance can
limit downstream retrieval even when reconstruction is accurate. We keep
these embeddings fixed across methods, but do not test alternative
representations.

The downstream study isolates tokenizer effects rather than maximizing
retrieval. We fix the generator, training and decoding, use one base model,
and do not compare model scales or systematically tune these choices. We
quantify collision cost only through upper recall@10 and recall@10; other
metrics may reveal different effects. Scores are therefore not best-case
estimates, and tokenizer effects may change with a larger or better-tuned
generator.

For recall@10, each generated SID is mapped to its first catalog member,
so collision cost depends on catalog ordering and the top-ten cutoff. Other
cutoffs or resolvers, including reranking all items that share an SID, could
change both the cost and the gain from collision reduction. Collision cost is
therefore protocol-specific rather than a complete measure of SID ambiguity.

\section*{Ethical Considerations}
The experiments use released datasets. SID collisions and resolver choices can affect
item exposure: collisions can hide items, popularity-based resolution can
favor frequent items, and aggressive separation can hurt SID generation.

Aggregate results may also hide persistent collisions or degraded retrieval
for particular categories or items. Although we report collisions involving
unseen items, we do not analyze results by category or frequency, or evaluate
fairness, diversity or information leakage. Deployment would require
monitoring and privacy review.

\bibliography{references}

\appendix
\section{Hyperparameters}
\label{app:hparams}

\ifarr
\begin{table*}[!tbp]
\else
\begin{table*}[t]
\fi
\caption{Hyperparameters of the public catalogs.}
\label{tab:hparams}
\footnotesize
\setlength{\tabcolsep}{4pt}
\ifarr\else\renewcommand{\arraystretch}{0.9}\fi %
\begin{fitbox}\begin{tabular}{@{}lccccc@{}}
\toprule
& MovieLens-32M
& NQ320K & ESCI & MS MARCO & AL-GR\\
\ifarr
Task & \shortstack{Next-item\\recommendation}
& \shortstack{Document\\retrieval} & \shortstack{Product\\search}
& \shortstack{Passage\\retrieval} & \shortstack{Next-item\\recommendation}\\
\else
Task & Next-item recommendation
& Document retrieval & Product search & Passage retrieval & Next-item recommendation\\
\fi
\midrule
\multicolumn{6}{@{}l}{\emph{RQ-VAE (shared by all approaches of a catalog)}}\\
Training data (items $\times$ dim.) & 10K $\times$ 1,024 %
& 110K $\times$ 4,096 & 482K $\times$ 768 & 1.0M $\times$ 768 & 25.0M $\times$ 512\\
Catalog items & Movies %
& Documents & Products & Passages & E-commerce items\\
Codebooks $\times$ codes & \multicolumn{5}{c}{$5\times256$}\\
Encoder and decoder & \multicolumn{5}{c}{MLP with hidden sizes 512, 256 and 128}\\
Latent dimension $d$ & 32 %
& \NqLatentDim{} & 32 & 32 & 64\\
Training epochs & 500 %
& \NqEpochs{} & 750 & 750 & 150\\
Global batch size & 4,096 %
& \NqBatchSize{} & 2,048 & 4,096 & 32,768\\
Learning rate (AdamW) & $10^{-3}$ %
& \NqLearningRate{} & $10^{-3}$ & $10^{-3}$ & $2\times10^{-4}$\\
Learning-rate decay & \multicolumn{4}{c}{$\times0.75$ every 100 epochs after epoch 200} & none\\
Autoencoder warm-up (epochs) & 50 %
& \NqWarmupEpochs{} & 50 & 50 & 40\\
Codebook fits & \multicolumn{5}{c}{mini-batch $k$-means after the warm-up, refit every \RqvaeRefitEpochs{} epochs}\\
$k$-means sample size & 100K %
& \NqKmeansSampleSize{} & 200K & 500K & 500K\\
VQ weights $\beta$, $\alpha$ & \multicolumn{5}{c}{$6.4\times10^{-5}$, 1}\\
Normalization & \multicolumn{5}{c}{$\ell_2$-normalized latent; residuals not normalized}\\
Validation split & \multicolumn{5}{c}{1\% of the items}\\
Tokenizer seeds & \multicolumn{5}{c}{\TokenizerSeeds{} per configuration}\\
Training hardware & \multicolumn{5}{c}{\GPUsPerRun{} $\times$ \RqvaeGPUModel{} GPUs per run}\\
\midrule
\multicolumn{6}{@{}l}{\emph{Calibrated \dscs weight $\lambda$ (margin $m=0.5$)}}\\
D$_{\rho=0.05}$ & $4.0\times10^{-5}$ %
& \NqDFiveWeight{} & $9.9\times10^{-4}$ & $4.0\times10^{-2}$ & $1.3\times10^{-2}$\\
D$_{\rho=0.2}$ & $1.6\times10^{-4}$ %
& \NqDTwentyWeight{} & $4.0\times10^{-3}$ & $8.7\times10^{-2}$ & $5.3\times10^{-2}$\\
D$_{\rho=0.05}$+S & $3.9\times10^{-5}$ %
& \NqDSFiveWeight{} & $1.3\times10^{-4}$ & $7.0\times10^{-3}$ & $4.6\times10^{-4}$\\
D$_{\rho=0.2}$+S & $1.5\times10^{-4}$ %
& \NqDSTwentyWeight{} & $5.1\times10^{-4}$ & $2.8\times10^{-2}$ & $1.8\times10^{-3}$\\
\midrule
\multicolumn{6}{@{}l}{\emph{Generative retrieval (shared by all tokenizers of a catalog)}}\\
Base model & \multicolumn{5}{c}{Qwen3-0.6B with 1,280 added SID tokens}\\
SFT input $\to$ output SID & \shortstack{$\le$10 movie SIDs\\$\to$ next movie} %
& \shortstack{question\\$\to$ document} & \shortstack{query\\$\to$ product} & \shortstack{query\\$\to$ passage} & \shortstack{$\le$100 item SIDs\\$\to$ next item}\\
CPT (embeddings and LM head) & 1 epoch, $5\times10^{-5}$ & \NqCptSetting{} & 1 epoch, $5\times10^{-5}$ & -- & --\\
CPT examples & 432K %
& \NqCptExamples{} & 827K & -- & --\\
SFT (all weights) & \multicolumn{5}{c}{2 epochs, learning rate $2\times10^{-5}$}\\
SFT examples & 198K %
& \NqSftExamples{} & 345K & 600K & 600K\\
CPT and SFT hardware & \multicolumn{5}{c}{\GPUsPerRun{} $\times$ \GeneratorGPUModel{} GPUs per run}\\
Batch size and warm-up & \multicolumn{5}{c}{128 (2 per GPU, 8 GPUs, 8 accumulation steps); warm-up over 5\% of the steps}\\
Sequence length, precision & \multicolumn{5}{c}{1,024 tokens, bf16}\\
Decoding & \multicolumn{5}{c}{trie-constrained beam search, 20 beams, 10 SIDs}\\
Test set & 3,000 users %
& \NqTestSet{} & 6,492 queries & 6,714 queries & 28,953 requests\\
\bottomrule
\end{tabular}\end{fitbox}
\end{table*}

Table~\ref{tab:hparams} lists the settings needed to reproduce the results on
the public catalogs: MovieLens-32M and AL-GR for next-item recommendation,
NQ320K for document retrieval, ESCI for product search, and MS MARCO for passage
retrieval. The table separates RQ-VAE training, calibrated collision-loss
weights, and generative retrieval. It expands the experimental design in
\S\ref{sec:setup}.

\paragraph{Shared tokenizer settings.}
A residual-quantized autoencoder (RQ-VAE) maps each item's input embedding
to a continuous latent. It quantizes that latent through successive
codebooks and reconstructs the input from the selected codes. The selected
code indices form the item's semantic ID (SID). In the table,
\emph{Training data} gives the number of item embeddings
and their input dimension; \emph{Latent dimension} gives the size of the
representation being quantized. The codebook row specifies the SID length
and the number of code choices at each stage. The encoder and decoder use
the same multilayer perceptron (MLP) hidden layers across catalogs, while
input dimensions, latent dimensions and training schedules follow the
listed catalog settings.

Within a catalog, all approaches share these settings and differ only in
the quantization path and collision loss. O denotes our in-house baseline
(\orig); S denotes Stage-Aware Quantized Residuals (\saqr). D adds Direct SID
Collision Separation (\dscs) to O, and D+S adds it to S. The warm-up trains the
autoencoder before the first codebook fit. Both paths then retain the same
periodic mini-batch $k$-means refits. Between refits, O gives the codebooks no
gradient, whereas S lets each codebook learn from its own residual, as
described in \S\ref{sec:saqr}. Latents are normalized before quantization;
the residuals passed between stages are not normalized.

\paragraph{Reading the calibrated weights.}
\dscs penalizes pairs of different items with distinct input embeddings
that share a complete SID and whose unit-norm encoder latents are closer
than the margin $m$. The target share $\rho$ sets the typical weighted
\dscs contribution relative to the tokenizer loss on the active path.
The table lists the resulting loss weight $\lambda$ for each catalog, path
and $\rho$. Low strength uses $\rho=\DscsRhoLow$ and high strength uses
$\rho=\DscsRhoHigh$. The margin is shared by the settings in this table.

The weight $\lambda$ follows from $\rho$ by the calibration rule of
\S\ref{sec:dscs}. On batches containing eligible colliding pairs, we
multiply $\rho$ by the ratio of the median path loss to the median \dscs
loss to set the initial weight. A cap limits unusually large weighted
collision-loss contributions relative to the path loss.
Consequently, the same $\rho$ can give different $\lambda$ values across
catalogs and paths; the raw weights alone do not indicate comparable loss
strength. Calibration is computed once from the checkpoint after the first
codebook fit. On MovieLens, where that checkpoint had no colliding pair, the
weights come from the checkpoint nine epochs later.

\paragraph{Shared generator recipe.}
All tokenizers of a catalog are compared with the same generator settings
and training examples. Recommendation inputs are histories of item SIDs;
the search and retrieval inputs are questions or queries. In each case,
the output is the target item's SID. On MovieLens
and ESCI, continued pre-training (CPT) first trains only the token embeddings
and the LM head, grounding the new SID tokens in item text. Supervised
fine-tuning (SFT) then trains all weights. NQ320K, MS MARCO and AL-GR add the
SID tokens directly in SFT; a dash in the CPT rows indicates that this step
is omitted. Within each catalog, every tokenizer uses the listed training
examples, optimization settings and trie-constrained decoding recipe.

\paragraph{Significance tests.}
We test differences in recall@10 with a paired bootstrap over test queries.
Two approaches on a catalog are evaluated on the same test queries. For each
query, recall@10 is the number of relevant items returned from the ten
decoded SIDs divided by the total number of relevant items for that query.
It is 0 or 1 when a query has a single relevant item. Subtracting one
approach's value from the other's gives one paired
difference per query. We resample the queries with replacement 10,000 times
and average the differences in each resample. The two-sided $p$-value is
twice the share of resampled averages on the less frequent side of zero,
capped at 1. We call a difference significant when $p<0.05$ and report
$p$-values only for significant differences. We do not correct for multiple
comparisons.

\section{SID structure after collision separation}
\label{app:sid-structure}

\ifarr
\begin{table*}[!tbp]
\else
\begin{table*}[t]
\fi
\caption{SID changes among pairs that collide under \orig}
\label{tab:split}
\footnotesize
\setlength{\tabcolsep}{2.6pt}
\begin{fitbox}\begin{tabular}{@{}lcccccccccccc@{}}
\toprule
& \multicolumn{6}{c}{Separated (\%) $\uparrow$} & \multicolumn{6}{c}{Scattered (\%) $\downarrow$}\\
\cmidrule(lr){2-7}\cmidrule(l){8-13}
Dataset & O$'$ & D$_{\rho=0.05}$ & D$_{\rho=0.2}$ & S & D$_{\rho=0.05}$+S & D$_{\rho=0.2}$+S & O$'$ & D$_{\rho=0.05}$ & D$_{\rho=0.2}$ & S & D$_{\rho=0.05}$+S & D$_{\rho=0.2}$+S\\
\midrule
MovieLens-32M & 84 & 100 & 100 & 100 & 100 & 100 & 77.9 & 92.2 & 93.5 & 89.6 & 84.4 & 88.3 \\
NQ320K & 84 & 85 & 84 & 71 & 80 & 76 & 9.9 & 13.1 & 10.3 & 5.2 & 6.3 & 6.0 \\
ESCI & 52 & 71 & 75 & 52 & 64 & 68 & 5.9 & 24.2 & 17.6 & 3.6 & 4.5 & 5.8 \\
MS MARCO & 85 & 90 & 91 & 83 & 88 & 90 & 16.9 & 23.1 & 26.3 & 12.5 & 16.8 & 18.7 \\
AL-GR & 64 & 66 & 66 & 63 & 65 & 65 & 18.1 & 43.8 & 55.7 & 11.4 & 13.5 & 18.7 \\
\bottomrule
\end{tabular}\end{fitbox}
\end{table*}

Table~\ref{tab:split} examines what happens to pairs of different items that
share a complete SID under the original residual-quantized autoencoder
(RQ-VAE) tokenizer (\orig, or O). A semantic ID (SID) is a sequence of code
indices, with its first code identifying the top-level group. Giving the
items different complete SIDs removes their collision with each other.
The position of their first difference also matters: a split at a later
code can distinguish related items while keeping their common top-level
group. This analysis adds a structural view to the collision rates in
Table~\ref{tab:tok} and to the shared-prefix examples in
\S\ref{sec:qualitative}.

\paragraph{How to read the table.}
Every column follows the same set of pairs that collide under O.
\emph{Separated} is the percentage assigned different complete SIDs by the
compared tokenizer. \emph{Scattered} is the percentage assigned different
first codes. Both percentages use all of the reference pairs as their
denominator; Scattered is not a percentage of the separated pairs alone.
A pair scattered across first codes is also separated. High Separated
together with low Scattered therefore means that more original collisions
are removed while more pairs retain a common first code. These are pair
statistics, whereas Table~\ref{tab:tok} measures the share of catalog items
in collisions. Separating a reference pair does not establish that either
item is free of collisions with other catalog members.

O$'$ is an independently retrained \orig tokenizer and provides the
ordinary-retraining baseline. D adds Direct SID Collision Separation
(\dscs), which pushes apart the continuous encoder latents of colliding
items. S uses Stage-Aware Quantized Residuals (\saqr), which lets each
codebook learn from its own stage's residual. D+S combines them. The
subscripts distinguish low strength ($\rho=\DscsRhoLow$) from high strength
($\rho=\DscsRhoHigh$).

\paragraph{What ordinary retraining changes.}
Outside MovieLens, O$'$ separates
\SepOrMin--\SepOrMax\% of the pairs but scatters only
\ScatOrMin--\ScatOrMax\% across first codes. Thus, many original collisions
disappear even without a new training objective, and most of these pairs
retain their shared first code. This baseline helps distinguish the effect
of a collision loss from changes caused by retraining.

\paragraph{\dscs on the \orig path.}
D separates more pairs than O$'$ on some catalogs, but scatters more at
both strengths on every catalog outside MovieLens. On ESCI, high-strength
D separates \SepESCID\% versus \SepESCIOr\% under O$'$, while scattering
\ScatESCID\% versus \ScatESCIOr\%.
On AL-GR, the increase in separation is small, while Scattered rises to
\ScatALD\% from \ScatALOr\%. The loss often removes a collision by changing
the top-level group. This is consistent with the concern in
\S\ref{sec:dscs}: the loss moves encoder latents while O's codebooks stay
fixed between refits. It provides structural context for the reconstruction
and retrieval losses reported in \S\ref{sec:dscsres}.

On NQ320K, low-strength D separates and scatters more pairs than high-strength
D. On ESCI, it separates fewer pairs but also scatters more. On MS MARCO and
AL-GR, low strength separates at most as many pairs and scatters fewer.
Lowering the strength therefore does not reduce first-code changes on
every catalog.

\paragraph{The \saqr path.}
S scatters fewer of O's colliding pairs than O$'$ on every catalog outside
MovieLens. For example, Scattered is \ScatESCIS\% versus \ScatESCIOr\% on
ESCI, \ScatMSS\% versus \ScatMSOr\% on MS MARCO, and \ScatALS\% versus
\ScatALOr\% on AL-GR.
It also separates no more of these pairs than retraining does; on ESCI,
both separate \SepESCIS\%. Thus, S retains a common first code for more of
these pairs without removing more of their collisions. A common first code
preserves a pair's top-level grouping, but does not ensure distinct complete
SIDs. Table~\ref{tab:split} follows only pairs that already collide under O;
it does not count new collisions between other items. Lower Scattered
therefore does not establish a lower catalog collision rate. As reported in
\S\ref{sec:saqrres}, \saqr improves reconstruction and retrieval but
increases SID collision rates in general.

\paragraph{\dscs on the \saqr path.}
Outside MovieLens, low-strength D+S separates more pairs than S, with some
increase in Scattered. Compared with D at the same strength, however, D+S
scatters fewer pairs on every catalog. On ESCI, low-strength D+S separates
\SepESCIDS\% and scatters \ScatESCIDS\%, whereas low-strength D separates
\SepESCIDfive\% and scatters \ScatESCIDfive\%. The comparison shows the
trade-off: D+S separates fewer pairs here, but fewer lose their shared
top-level group.

Raising D+S's strength separates at least as many pairs and scatters more
on ESCI, MS MARCO and AL-GR. It separates and scatters fewer on NQ320K.
These differences reinforce the need to check strength on each catalog.
The main results in \S\ref{sec:jointres} show that high-strength D+S has
lower recall@10 than low-strength D+S on every catalog, even where
the stronger loss separates more original pairs.

\paragraph{Exceptions and limits.}
MovieLens should be read separately. Its \orig tokenizer combines few
full-catalog collisions with low hit@10.
Even O$'$ separates \SepMLOr\% and scatters \ScatMLOr\%, so a high Scattered
value has a different context here. The MovieLens reconstruction and
retrieval results in \S\ref{sec:saqrres} remain necessary to assess the
alternative tokenizers.

Some collisions cannot be removed from the available input. On AL-GR,
\AllCollideAL\% of these pairs collide under all compared tokenizers; almost
all have duplicated input embeddings.
A deterministic tokenizer cannot
separate items with identical inputs. Pairs with identical inputs are
excluded from the eligible \dscs pairs in \S\ref{sec:dscs}; increasing the
loss strength cannot create information that distinguishes their inputs.

\paragraph{Conclusion.}
The table supports choosing the quantization path and collision strength
jointly, as recommended in \S\ref{sec:recipe}. D+S preserves the shared first
code for more original colliding pairs than same-strength D. This is
consistent with the mechanism proposed in \S\ref{sec:joint}, where codebooks
adapt while the collision loss moves encoder latents.

These structural statistics complement the catalog collision rates.
hit@10 (Table~\ref{tab:recon}) measures recovery of input embeddings;
recall@10 (Table~\ref{tab:down}) requires generated SIDs to resolve to
relevant items. We use all three metrics to assess tokenizer performance.

\section{Additional qualitative examples}
\label{app:more-examples}

\ifarr
\ifarr
\begin{table*}[!tbp]
\else
\begin{table*}[t]
\fi
\caption{Top-ranked MS MARCO passages and their SIDs. Passages are shown by short descriptions.}
\label{tab:examples-ms}
\footnotesize
\setlength{\tabcolsep}{4pt}
\begin{fitbox}\begin{tabular}{@{}llllcc@{}}
\toprule
Approach & Returned passage & Returned SID & Relevant passage's SID &
\shortstack{Shared\\codes} & \shortstack{Passages\\with SID}\\
\midrule
\multicolumn{6}{@{}l}{\textit{what is pineal gland used for} \quad relevant passage: Pineal gland secretes melatonin}\\
O & Thymus gland hormones & \texttt{\textbf{201}-140-10-110-237} & \texttt{201-189-10-116-69} & 1 & 1 \\
D$_{\rho=0.05}$ & Hormones acting on the testes & \texttt{\textbf{150-39-135}-52-103} & \texttt{150-39-135-235-78} & 3 & 1 \\
D$_{\rho=0.2}$ & Function of the thyroid gland & \texttt{160-232-163-80-15} & \texttt{86-232-204-253-246} & 0 & 1 \\
S & Pineal gland: melatonin and sleep & \texttt{\textbf{162}-71-146-177-39} & \texttt{162-64-203-157-179} & 1 & 1 \\
D$_{\rho=0.05}$+S & Pineal gland secretes melatonin & \texttt{\textbf{159-192-132-68-143}} & \texttt{159-192-132-68-143} & 5 & 1 \\
D$_{\rho=0.2}$+S & Location of the pineal gland & \texttt{7-162-84-14-230} & \texttt{235-93-203-55-250} & 0 & 1 \\
\midrule
\multicolumn{6}{@{}l}{\textit{how to extract month from date} \quad relevant passage: Excel: month name from a date}\\
O & Excel: INDEX and MATCH lookup & \texttt{\textbf{123}-110-53-89-21} & \texttt{123-97-220-37-247} & 1 & 1 \\
D$_{\rho=0.05}$ & PHP: counting business days & \texttt{\textbf{41}-221-22-74-228} & \texttt{41-176-22-233-160} & 1 & 1 \\
D$_{\rho=0.2}$ & Excel: inserting today's date and time & \texttt{\textbf{74-206}-27-97-74} & \texttt{74-206-17-67-47} & 2 & 1 \\
S & Excel: month name, near-duplicate passage & \texttt{\textbf{109-152}-107-117-13} & \texttt{109-152-21-219-173} & 2 & 1 \\
D$_{\rho=0.05}$+S & Excel: month name from a date & \texttt{\textbf{175-160-104-252-200}} & \texttt{175-160-104-252-200} & 5 & 1 \\
D$_{\rho=0.2}$+S & Excel: inserting today's date & \texttt{\textbf{187-168}-254-53-60} & \texttt{187-168-175-221-222} & 2 & 1 \\
\bottomrule
\end{tabular}\end{fitbox}
\end{table*}
\ifarr
\begin{table*}[!tbp]
\else
\begin{table*}[t]
\fi
\caption{Top-ranked MovieLens-32M movies and their SIDs. Each query is a user's ten most recent movies; the last three are shown.}
\label{tab:examples-ml}
\footnotesize
\setlength{\tabcolsep}{4pt}
\begin{fitbox}\begin{tabular}{@{}llllcc@{}}
\toprule
Approach & Returned movie & Returned SID & Next movie's SID &
\shortstack{Shared\\codes} & \shortstack{Movies\\with SID}\\
\midrule
\multicolumn{6}{@{}l}{last watched: \textit{Order of the Phoenix}, \textit{Half-Blood Prince}, \textit{Deathly Hallows 1} \quad next movie: Deathly Hallows 2 (2011)}\\
O & Goblet of Fire (2005) & \texttt{26-3-76-99-86} & \texttt{178-91-76-194-86} & 0 & 1 \\
D$_{\rho=0.05}$ & Deathly Hallows 2 (2011) & \texttt{\textbf{184-249-235-118-10}} & \texttt{184-249-235-118-10} & 5 & 1 \\
D$_{\rho=0.2}$ & Prisoner of Azkaban (2004) & \texttt{\textbf{83-58}-213-16-176} & \texttt{83-58-120-54-249} & 2 & 1 \\
S & Deathly Hallows 2 (2011) & \texttt{\textbf{158-53-222-29-188}} & \texttt{158-53-222-29-188} & 5 & 1 \\
D$_{\rho=0.05}$+S & Deathly Hallows 2 (2011) & \texttt{\textbf{158-175-254-54-69}} & \texttt{158-175-254-54-69} & 5 & 1 \\
D$_{\rho=0.2}$+S & Deathly Hallows 2 (2011) & \texttt{\textbf{168-109-16-144-222}} & \texttt{168-109-16-144-222} & 5 & 1 \\
\midrule
\multicolumn{6}{@{}l}{last watched: \textit{Salmon Fishing in the Yemen}, \textit{Iron Man}, \textit{Man of Steel} \quad next movie: The Avengers (2012)}\\
O & The Avengers (2012) & \texttt{\textbf{11-137-160-49-86}} & \texttt{11-137-160-49-86} & 5 & 1 \\
D$_{\rho=0.05}$ & Avatar (2009) & \texttt{17-101-16-18-167} & \texttt{46-241-151-49-173} & 0 & 1 \\
D$_{\rho=0.2}$ & The Avengers (2012) & \texttt{\textbf{109-4-166-149-231}} & \texttt{109-4-166-149-231} & 5 & 1 \\
S & Thor (2011) & \texttt{\textbf{106}-86-96-228-66} & \texttt{106-241-106-101-199} & 1 & 1 \\
D$_{\rho=0.05}$+S & The Avengers (2012) & \texttt{\textbf{116-213-85-189-87}} & \texttt{116-213-85-189-87} & 5 & 1 \\
D$_{\rho=0.2}$+S & The Avengers (2012) & \texttt{\textbf{45-180-18-57-3}} & \texttt{45-180-18-57-3} & 5 & 1 \\
\bottomrule
\end{tabular}\end{fitbox}
\end{table*}
\ifarr
\begin{table*}[!tbp]
\else
\begin{table*}[t]
\fi
\caption{Top-ranked NQ320K documents and their SIDs. Documents are shown by their Wikipedia page titles.}
\label{tab:examples-nq}
\footnotesize
\setlength{\tabcolsep}{4pt}
\begin{fitbox}\begin{tabular}{@{}llllcc@{}}
\toprule
Approach & Returned document & Returned SID & Relevant document's SID &
\shortstack{Shared\\codes} & \shortstack{Documents\\with SID}\\
\midrule
\multicolumn{6}{@{}l}{\textit{how many episodes in series 7 of game of thrones are there} \quad relevant document: Game of Thrones (season 7)}\\
O & List of Game of Thrones episodes & \texttt{\textbf{127}-137-251-42-173} & \texttt{127-18-214-97-3} & 1 & 1 \\
D$_{\rho=0.05}$ & Game of Thrones (season 8) & \texttt{\textbf{127-159-174}-70-189} & \texttt{127-159-174-10-191} & 3 & 1 \\
D$_{\rho=0.2}$ & List of Game of Thrones episodes & \texttt{\textbf{145}-87-86-174-175} & \texttt{145-71-100-159-85} & 1 & 1 \\
S & List of Game of Thrones episodes & \texttt{\textbf{118}-110-43-5-221} & \texttt{118-202-155-81-212} & 1 & 1 \\
D$_{\rho=0.05}$+S & Game of Thrones (season 7) & \texttt{\textbf{170-12-34-183-158}} & \texttt{170-12-34-183-158} & 5 & 1 \\
D$_{\rho=0.2}$+S & Game of Thrones (season 6) & \texttt{\textbf{4-129-251}-137-232} & \texttt{4-129-251-243-38} & 3 & 1 \\
\midrule
\multicolumn{6}{@{}l}{\textit{are red giant stars typically more massive than main sequence stars} \quad relevant document: Red giant}\\
O & Galaxy formation and evolution & \texttt{\textbf{166}-7-48-44-75} & \texttt{166-220-187-170-175} & 1 & 1 \\
D$_{\rho=0.05}$ & List of brightest stars & \texttt{\textbf{241}-211-35-183-21} & \texttt{241-108-104-203-234} & 1 & 1 \\
D$_{\rho=0.2}$ & Galaxy & \texttt{\textbf{4}-113-114-34-30} & \texttt{4-29-47-34-108} & 1 & 1 \\
S & Main sequence & \texttt{\textbf{109-101-204-119}-89} & \texttt{109-101-204-119-150} & 4 & 1 \\
D$_{\rho=0.05}$+S & Red giant & \texttt{\textbf{222-175-160-187-105}} & \texttt{222-175-160-187-105} & 5 & 1 \\
D$_{\rho=0.2}$+S & Solar core & \texttt{\textbf{150}-59-38-241-179} & \texttt{150-221-8-185-179} & 1 & 1 \\
\bottomrule
\end{tabular}\end{fitbox}
\end{table*}
\ifarr
\begin{table*}[!tbp]
\else
\begin{table*}[t]
\fi
\caption{Collision pairs from MovieLens-32M.}
\label{tab:pairs-ml-esci}
\footnotesize
\setlength{\tabcolsep}{3pt}
\renewcommand{\arraystretch}{0.85}
\begin{fitbox}\begin{tabular}{@{}l>{\raggedright\arraybackslash}p{3.1cm}>{\raggedright\arraybackslash}p{3.1cm}c>{\raggedright\arraybackslash}p{3.1cm}>{\raggedright\arraybackslash}p{3.1cm}c@{}}
\toprule
Approach & A: Sonic the Hedgehog (2020) & B: Sonic the Hedgehog 2 (2022) & Shared & A: The Pink Panther Strikes Again (1976) & B: Revenge of the Pink Panther (1978) & Shared \\
\midrule
O & \texttt{168-179-199-117-12} & \texttt{168-179-199-117-12} & 5 & \texttt{141-65-179-199-147} & \texttt{141-65-179-199-147} & 5 \\
D$_{\rho=0.05}$ & \texttt{87-246-125-18-238} & \texttt{87-246-125-24-202} & \textbf{3} & \texttt{40-78-58-120-90} & \texttt{40-19-175-102-200} & 1 \\
D$_{\rho=0.2}$ & \texttt{120-197-83-78-126} & \texttt{120-83-140-72-107} & 1 & \texttt{144-39-93-159-176} & \texttt{221-130-126-104-189} & 0 \\
S & \texttt{139-40-155-88-35} & \texttt{139-205-37-151-35} & 1 & \texttt{54-128-187-69-130} & \texttt{54-175-246-176-116} & 1 \\
D$_{\rho=0.05}$+S & \texttt{119-79-216-81-19} & \texttt{119-79-137-227-178} & 2 & \texttt{128-132-65-137-147} & \texttt{128-50-192-30-161} & 1 \\
D$_{\rho=0.2}$+S & \texttt{212-5-197-221-40} & \texttt{212-5-201-206-98} & 2 & \texttt{181-182-69-144-98} & \texttt{181-169-158-91-57} & 1 \\
\bottomrule
\end{tabular}\end{fitbox}
\end{table*}
\fi

Tables~\ref{tab:examples-ms}--\ref{tab:pairs-ml-esci} extend the qualitative
analysis in \S\ref{sec:qualitative} to more catalogs. We moved them to the
appendix for space.

\paragraph{How to read the tables.}
Tables~\ref{tab:examples-ms}, \ref{tab:examples-ml} and \ref{tab:examples-nq}
show top-ranked outputs for MS MARCO, MovieLens-32M and NQ320K. As in
Table~\ref{tab:examples-main}, each row maps an approach's top-ranked SID to
its first catalog member. These tables also include the relevant item's
SID for comparison. \emph{Shared codes} counts the leading codes shared by
the returned SID and the relevant item's SID; for MovieLens, the relevant item is the user's next
movie. The last column counts the catalog items with the returned SID.
Table~\ref{tab:pairs-ml-esci} follows the format of Table~\ref{tab:pairs-nq-ms}
for MovieLens-32M. It lists the SIDs of two items that share a full
SID under O, and \emph{Shared} counts their common leading codes.

\paragraph{How we chose the examples.}
For MS MARCO and NQ320K (Tables~\ref{tab:examples-ms} and
\ref{tab:examples-nq}), we chose test queries where the top-ranked SID of
low-strength D+S shares more leading codes with a relevant item's SID than that
of any other approach. On MovieLens, a wrong top-ranked SID rarely shares any
code with the next movie's SID. For Table~\ref{tab:examples-ml}, we therefore
chose users for whom low-strength D+S returns the next movie and several other
approaches return the same or a related film. These examples favor D+S by
construction. They show how the approaches can differ, not how
often; Table~\ref{tab:down} gives the aggregate comparison.
No MovieLens pair that collides under O keeps a long shared prefix under D+S,
so Table~\ref{tab:pairs-ml-esci} shows two pairs of related films from those
collisions.

\paragraph{What the retrieval examples show.}
Every returned SID in Tables~\ref{tab:examples-ms}, \ref{tab:examples-ml}
and \ref{tab:examples-nq} identifies a single catalog item. Differences in
these outputs
\ifarr\newpage\noindent\fi
therefore reflect which SID is generated, rather than a choice among
several items sharing that SID. In MS MARCO's pineal-gland
example, S returns a passage on melatonin and sleep, while low-strength D+S
returns the annotated passage on melatonin secretion. For NQ320K's red-giant
query, S returns \emph{Main sequence}, while low-strength D+S returns the
relevant document, \emph{Red giant}. In MovieLens's Avengers example, S
returns \emph{Thor}, while low-strength D+S returns the next movie,
\emph{The Avengers}. These cases show that a related item or a long shared
prefix can still miss the annotated target. They illustrate top-ranked
outputs; recall@10 in Table~\ref{tab:down} evaluates the full returned list
across test queries.

\paragraph{What the pairs show.}
Both D+S strengths separate the MovieLens pairs in
Table~\ref{tab:pairs-ml-esci} near the top of the SID hierarchy. For the
Sonic pair, low-strength D retains a longer shared prefix than either D+S
strength. The joint method's structural advantage in
Table~\ref{tab:split} is aggregate; it does not guarantee a longer prefix
for every pair.

\ifarr\else
\ifarr
\begin{table*}[!tbp]
\else
\begin{table*}[t]
\fi
\caption{Top-ranked MS MARCO passages and their SIDs. Passages are shown by short descriptions.}
\label{tab:examples-ms}
\footnotesize
\setlength{\tabcolsep}{4pt}
\begin{fitbox}\begin{tabular}{@{}llllcc@{}}
\toprule
Approach & Returned passage & Returned SID & Relevant passage's SID &
\shortstack{Shared\\codes} & \shortstack{Passages\\with SID}\\
\midrule
\multicolumn{6}{@{}l}{\textit{what is pineal gland used for} \quad relevant passage: Pineal gland secretes melatonin}\\
O & Thymus gland hormones & \texttt{\textbf{201}-140-10-110-237} & \texttt{201-189-10-116-69} & 1 & 1 \\
D$_{\rho=0.05}$ & Hormones acting on the testes & \texttt{\textbf{150-39-135}-52-103} & \texttt{150-39-135-235-78} & 3 & 1 \\
D$_{\rho=0.2}$ & Function of the thyroid gland & \texttt{160-232-163-80-15} & \texttt{86-232-204-253-246} & 0 & 1 \\
S & Pineal gland: melatonin and sleep & \texttt{\textbf{162}-71-146-177-39} & \texttt{162-64-203-157-179} & 1 & 1 \\
D$_{\rho=0.05}$+S & Pineal gland secretes melatonin & \texttt{\textbf{159-192-132-68-143}} & \texttt{159-192-132-68-143} & 5 & 1 \\
D$_{\rho=0.2}$+S & Location of the pineal gland & \texttt{7-162-84-14-230} & \texttt{235-93-203-55-250} & 0 & 1 \\
\midrule
\multicolumn{6}{@{}l}{\textit{how to extract month from date} \quad relevant passage: Excel: month name from a date}\\
O & Excel: INDEX and MATCH lookup & \texttt{\textbf{123}-110-53-89-21} & \texttt{123-97-220-37-247} & 1 & 1 \\
D$_{\rho=0.05}$ & PHP: counting business days & \texttt{\textbf{41}-221-22-74-228} & \texttt{41-176-22-233-160} & 1 & 1 \\
D$_{\rho=0.2}$ & Excel: inserting today's date and time & \texttt{\textbf{74-206}-27-97-74} & \texttt{74-206-17-67-47} & 2 & 1 \\
S & Excel: month name, near-duplicate passage & \texttt{\textbf{109-152}-107-117-13} & \texttt{109-152-21-219-173} & 2 & 1 \\
D$_{\rho=0.05}$+S & Excel: month name from a date & \texttt{\textbf{175-160-104-252-200}} & \texttt{175-160-104-252-200} & 5 & 1 \\
D$_{\rho=0.2}$+S & Excel: inserting today's date & \texttt{\textbf{187-168}-254-53-60} & \texttt{187-168-175-221-222} & 2 & 1 \\
\bottomrule
\end{tabular}\end{fitbox}
\end{table*}
\ifarr
\begin{table*}[!tbp]
\else
\begin{table*}[t]
\fi
\caption{Top-ranked MovieLens-32M movies and their SIDs. Each query is a user's ten most recent movies; the last three are shown.}
\label{tab:examples-ml}
\footnotesize
\setlength{\tabcolsep}{4pt}
\begin{fitbox}\begin{tabular}{@{}llllcc@{}}
\toprule
Approach & Returned movie & Returned SID & Next movie's SID &
\shortstack{Shared\\codes} & \shortstack{Movies\\with SID}\\
\midrule
\multicolumn{6}{@{}l}{last watched: \textit{Order of the Phoenix}, \textit{Half-Blood Prince}, \textit{Deathly Hallows 1} \quad next movie: Deathly Hallows 2 (2011)}\\
O & Goblet of Fire (2005) & \texttt{26-3-76-99-86} & \texttt{178-91-76-194-86} & 0 & 1 \\
D$_{\rho=0.05}$ & Deathly Hallows 2 (2011) & \texttt{\textbf{184-249-235-118-10}} & \texttt{184-249-235-118-10} & 5 & 1 \\
D$_{\rho=0.2}$ & Prisoner of Azkaban (2004) & \texttt{\textbf{83-58}-213-16-176} & \texttt{83-58-120-54-249} & 2 & 1 \\
S & Deathly Hallows 2 (2011) & \texttt{\textbf{158-53-222-29-188}} & \texttt{158-53-222-29-188} & 5 & 1 \\
D$_{\rho=0.05}$+S & Deathly Hallows 2 (2011) & \texttt{\textbf{158-175-254-54-69}} & \texttt{158-175-254-54-69} & 5 & 1 \\
D$_{\rho=0.2}$+S & Deathly Hallows 2 (2011) & \texttt{\textbf{168-109-16-144-222}} & \texttt{168-109-16-144-222} & 5 & 1 \\
\midrule
\multicolumn{6}{@{}l}{last watched: \textit{Salmon Fishing in the Yemen}, \textit{Iron Man}, \textit{Man of Steel} \quad next movie: The Avengers (2012)}\\
O & The Avengers (2012) & \texttt{\textbf{11-137-160-49-86}} & \texttt{11-137-160-49-86} & 5 & 1 \\
D$_{\rho=0.05}$ & Avatar (2009) & \texttt{17-101-16-18-167} & \texttt{46-241-151-49-173} & 0 & 1 \\
D$_{\rho=0.2}$ & The Avengers (2012) & \texttt{\textbf{109-4-166-149-231}} & \texttt{109-4-166-149-231} & 5 & 1 \\
S & Thor (2011) & \texttt{\textbf{106}-86-96-228-66} & \texttt{106-241-106-101-199} & 1 & 1 \\
D$_{\rho=0.05}$+S & The Avengers (2012) & \texttt{\textbf{116-213-85-189-87}} & \texttt{116-213-85-189-87} & 5 & 1 \\
D$_{\rho=0.2}$+S & The Avengers (2012) & \texttt{\textbf{45-180-18-57-3}} & \texttt{45-180-18-57-3} & 5 & 1 \\
\bottomrule
\end{tabular}\end{fitbox}
\end{table*}
\ifarr
\begin{table*}[!tbp]
\else
\begin{table*}[t]
\fi
\caption{Top-ranked NQ320K documents and their SIDs. Documents are shown by their Wikipedia page titles.}
\label{tab:examples-nq}
\footnotesize
\setlength{\tabcolsep}{4pt}
\begin{fitbox}\begin{tabular}{@{}llllcc@{}}
\toprule
Approach & Returned document & Returned SID & Relevant document's SID &
\shortstack{Shared\\codes} & \shortstack{Documents\\with SID}\\
\midrule
\multicolumn{6}{@{}l}{\textit{how many episodes in series 7 of game of thrones are there} \quad relevant document: Game of Thrones (season 7)}\\
O & List of Game of Thrones episodes & \texttt{\textbf{127}-137-251-42-173} & \texttt{127-18-214-97-3} & 1 & 1 \\
D$_{\rho=0.05}$ & Game of Thrones (season 8) & \texttt{\textbf{127-159-174}-70-189} & \texttt{127-159-174-10-191} & 3 & 1 \\
D$_{\rho=0.2}$ & List of Game of Thrones episodes & \texttt{\textbf{145}-87-86-174-175} & \texttt{145-71-100-159-85} & 1 & 1 \\
S & List of Game of Thrones episodes & \texttt{\textbf{118}-110-43-5-221} & \texttt{118-202-155-81-212} & 1 & 1 \\
D$_{\rho=0.05}$+S & Game of Thrones (season 7) & \texttt{\textbf{170-12-34-183-158}} & \texttt{170-12-34-183-158} & 5 & 1 \\
D$_{\rho=0.2}$+S & Game of Thrones (season 6) & \texttt{\textbf{4-129-251}-137-232} & \texttt{4-129-251-243-38} & 3 & 1 \\
\midrule
\multicolumn{6}{@{}l}{\textit{are red giant stars typically more massive than main sequence stars} \quad relevant document: Red giant}\\
O & Galaxy formation and evolution & \texttt{\textbf{166}-7-48-44-75} & \texttt{166-220-187-170-175} & 1 & 1 \\
D$_{\rho=0.05}$ & List of brightest stars & \texttt{\textbf{241}-211-35-183-21} & \texttt{241-108-104-203-234} & 1 & 1 \\
D$_{\rho=0.2}$ & Galaxy & \texttt{\textbf{4}-113-114-34-30} & \texttt{4-29-47-34-108} & 1 & 1 \\
S & Main sequence & \texttt{\textbf{109-101-204-119}-89} & \texttt{109-101-204-119-150} & 4 & 1 \\
D$_{\rho=0.05}$+S & Red giant & \texttt{\textbf{222-175-160-187-105}} & \texttt{222-175-160-187-105} & 5 & 1 \\
D$_{\rho=0.2}$+S & Solar core & \texttt{\textbf{150}-59-38-241-179} & \texttt{150-221-8-185-179} & 1 & 1 \\
\bottomrule
\end{tabular}\end{fitbox}
\end{table*}
\ifarr
\begin{table*}[!tbp]
\else
\begin{table*}[t]
\fi
\caption{Collision pairs from MovieLens-32M.}
\label{tab:pairs-ml-esci}
\footnotesize
\setlength{\tabcolsep}{3pt}
\renewcommand{\arraystretch}{0.85}
\begin{fitbox}\begin{tabular}{@{}l>{\raggedright\arraybackslash}p{3.1cm}>{\raggedright\arraybackslash}p{3.1cm}c>{\raggedright\arraybackslash}p{3.1cm}>{\raggedright\arraybackslash}p{3.1cm}c@{}}
\toprule
Approach & A: Sonic the Hedgehog (2020) & B: Sonic the Hedgehog 2 (2022) & Shared & A: The Pink Panther Strikes Again (1976) & B: Revenge of the Pink Panther (1978) & Shared \\
\midrule
O & \texttt{168-179-199-117-12} & \texttt{168-179-199-117-12} & 5 & \texttt{141-65-179-199-147} & \texttt{141-65-179-199-147} & 5 \\
D$_{\rho=0.05}$ & \texttt{87-246-125-18-238} & \texttt{87-246-125-24-202} & \textbf{3} & \texttt{40-78-58-120-90} & \texttt{40-19-175-102-200} & 1 \\
D$_{\rho=0.2}$ & \texttt{120-197-83-78-126} & \texttt{120-83-140-72-107} & 1 & \texttt{144-39-93-159-176} & \texttt{221-130-126-104-189} & 0 \\
S & \texttt{139-40-155-88-35} & \texttt{139-205-37-151-35} & 1 & \texttt{54-128-187-69-130} & \texttt{54-175-246-176-116} & 1 \\
D$_{\rho=0.05}$+S & \texttt{119-79-216-81-19} & \texttt{119-79-137-227-178} & 2 & \texttt{128-132-65-137-147} & \texttt{128-50-192-30-161} & 1 \\
D$_{\rho=0.2}$+S & \texttt{212-5-197-221-40} & \texttt{212-5-201-206-98} & 2 & \texttt{181-182-69-144-98} & \texttt{181-169-158-91-57} & 1 \\
\bottomrule
\end{tabular}\end{fitbox}
\end{table*}
\fi

\end{document}